\pdfoutput=1
\documentclass[10pt,twoside,twocolumn]{article}

\usepackage[
  letterpaper,
  textwidth=7.1in,
  textheight=9.1in,
  columnsep=0.3125in,
  headheight=12pt,
  headsep=18pt,
  centering,
]{geometry}
\usepackage[american]{babel}
\usepackage[authoryear,round]{natbib}
\bibpunct{(}{)}{;}{a}{}{,}
\usepackage{mathtools}
\usepackage[T1]{fontenc}
\usepackage[p,scaled=0.93]{erewhon}
\usepackage[utopia,scaled=0.93]{newtxmath}
\usepackage{bm}
\usepackage{microtype}
\usepackage{graphicx}
\usepackage{pgf}
\usepackage{environ}
\usepackage{etoolbox}
\usepackage{titlesec}
\usepackage[
  font=small,
  labelfont=sc,
  labelsep=period,
  justification=justified,
  singlelinecheck=false,
  skip=6pt,
]{caption}
\usepackage{fancyhdr}
\usepackage{cuted}
\usepackage{flushend}
\usepackage{xcolor}
\definecolor{xlinkcolor}{cmyk}{1,1,0,0}
\usepackage[
  colorlinks=true,
  linkcolor=xlinkcolor,
  citecolor=xlinkcolor,
  urlcolor=xlinkcolor,
]{hyperref}

\usepackage{xcolor}

\newcommand{\papertitle}{%
  On the ultraviolet catastrophe of the acoustic resonant drag instability}
\newcommand{\papershorttitle}{%
  On the ultraviolet catastrophe of the acoustic RDI}
\newcommand{\papershortauthors}{Heinemann and Pessah}
\newcommand{\paperauthorone}{Tobias P. Heinemann}
\newcommand{\paperauthoroneaffiliation}{%
  Independent Researcher, Leiden, The Netherlands}
\newcommand{\paperauthoroneemail}{tobias.heinemann@gmail.com}

\newcommand{\paperauthortwo}{Martin E. Pessah}

\newcommand{\paperauthortwoaffiliation}{%
  Niels Bohr International Academy, Niels Bohr Institute,
  Blegdamsvej 17, DK-2100 Copenhagen \O, Denmark}

\graphicspath{{figures/}}

\newcommand{\cs}{c}
\newcommand{\arel}{a}
\newcommand{\vmin}{v_{\min}}
\newcommand{\vmax}{v_{\max}}

\newcommand{\taumax}{\tau_{\max}}
\newcommand{\kpar}{k_\parallel}

\newcommand{\dotprod}{\boldsymbol{\cdot}}
\newcommand{\diff}{\mathop{}\!\mathrm{d}}
\DeclarePairedDelimiter\avg{\langle}{\rangle}
\AtBeginDocument{%
  \renewcommand{\Re}{\operatorname{Re}}%
  \renewcommand{\Im}{\operatorname{Im}}%
}

\titleformat{\section}
  {\normalfont\small\filcenter}
  {\thesection.}{0.5em}{\MakeUppercase}
\titlespacing*{\section}{0pt}{14pt plus 4pt minus 2pt}{6pt}

\RenewEnviron{abstract}{%
  \twocolumn[{%
    \thispagestyle{empty}%
    \begin{center}
      {\large\papertitle\par}
      \vspace{14pt}
      {\scshape\paperauthorone\par}
      {\small\itshape\paperauthoroneaffiliation\par}
      \vspace{8pt}
      {\scshape\paperauthortwo\par}
      {\small\itshape\paperauthortwoaffiliation\par}
      \vspace{16pt}
      {\small ABSTRACT\par}
    \end{center}
    \vspace{-2pt}
    {\leftskip=0.5in \rightskip=0.5in \BODY\par}
    \vspace{18pt}
  }]%
  \begin{NoHyper}%
  \footnotetext{\raggedright Corresponding author: \paperauthorone,
    \href{mailto:\paperauthoroneemail}{\mbox{\paperauthoroneemail}}}%
  \end{NoHyper}%
}

\newenvironment{acknowledgments}
  {\section*{Acknowledgments}\noindent\ignorespaces}
  {\par}

\newif\ifpaperinstrip
\let\papermainappendix\appendix
\renewcommand{\appendix}{%
  \begin{strip}%
  \global\paperinstriptrue
  \setlength{\parindent}{1.2em}%
  \setlength{\parskip}{0pt plus 1pt}%
  \papermainappendix
  \par
  \noindent\makebox[\linewidth][c]{\small APPENDIX}\par
  \counterwithin{equation}{section}%
  \renewcommand{\theequation}{\thesection\arabic{equation}}%
}

\makeatletter
\pretocmd{\bibliography}{%
  \ifpaperinstrip\par\end{strip}\global\paperinstripfalse\fi
  \ifdim\@colht<6\baselineskip\clearpage\fi
  \begin{strip}%
  \noindent\makebox[\linewidth][c]{\small REFERENCES}\par
  \end{strip}%
}{}{}
\makeatother
\hypersetup{
  pdftitle={\papertitle},
  pdfauthor={\paperauthorone{} and \paperauthortwo},
}

\begin{document}

\begin{abstract}
  The acoustic resonant drag instability of dust drifting through gas, as in outflows driven by radiation pressure, has an ultraviolet catastrophe: for a single grain size, its growth rate increases without limit with wavenumber.
  For waves along the drift, a distribution of grain sizes, and hence of drift speeds, is known to stabilize short wavelengths.
  We show that this need not hold for oblique waves.
  We find that grains drifting slower than the resonant speed drive the sound wave, while faster grains damp it, and that at short wavelengths the two cancel when the resonant speed lies inside the distribution.
  For a top-hat distribution, the wave resonant with the fastest grains has no faster grains to cancel the slower ones, and it grows at arbitrarily short wavelengths, at a rate that levels off.
  Smoothing the sharp upper edge of the distribution restores a cutoff, at a wavenumber inversely proportional to the smoothing width.
  The shortest unstable wavelength is therefore set by how sharply the distribution ends at its fastest grains, rather than by its width.
  In a dusty outflow, the instability thus amplifies structure down to a scale that depends on how the size distribution ends at its largest grains.
\end{abstract}

\section{Introduction}
\label{sec:introduction}

Dust grains that drift through gas can destabilize the waves that the gas supports.
This instability grows fastest at resonance, when the drift velocity projected onto the wavevector matches the phase speed of the wave, and is therefore known as the resonant drag instability \citep[RDI;][]{Squire2018a}.
The growing wave compresses the dust, which makes the RDI a candidate for seeding dust structure wherever grains drift through gas.
Resonance with sound waves requires supersonic drift, as in outflows driven by radiation pressure on dust.
For a single grain size, the resulting acoustic RDI has an ultraviolet catastrophe: its growth rate increases without limit with wavenumber, even at vanishingly small dust-to-gas ratios \citep{Hopkins2018}.

Real dust populations span a range of grain sizes and hence of drift speeds.
\citet{Paardekooper2025} solved the linear problem for a continuous distribution of stopping times and found that this spread stabilizes the short wavelengths that grow fastest for a single size, so that growth survives only below a cutoff wavenumber.
They worked in one dimension, with the wavevector along the drift.
The same equations describe an oblique wave in three dimensions, with the drift replaced by its projection onto the wavevector \citep{Magnan2024a}.
The one-dimensional calculation therefore amounts to choosing the orientation at which a single reference grain size is resonant and keeping it fixed as the distribution widens.
With a spread of drift speeds, however, tilting the wavevector brings faster grains into resonance, and \citet{Squire2022} found that resonant growth survives only close to resonance with the largest, fastest-drifting grains.

In this paper, we ask whether this oblique growth persists to arbitrarily short wavelengths.
The underlying question is common to RDIs: what determines whether grains with a range of drift speeds together amplify a wave?
After setting up the model and its dispersion relation in Sections~\ref{sec:model} and~\ref{sec:dispersion}, we follow the energy of the sound wave in Section~\ref{sec:drive} and find that grains drifting slower than the resonant ones drive it, while faster grains damp it.
In Section~\ref{sec:spread}, we show that these opposing contributions cancel at short wavelengths when the distribution contains grains on both sides of the resonance.
In Section~\ref{sec:sharp}, we compute how the growth rate depends on the orientation of the wavevector for the top-hat distribution of \citet{Paardekooper2025}.
Along the drift, the sound wave is damped beyond a cutoff wavenumber, but at the orientation resonant with the fastest grains it grows at all wavenumbers.
The spread of drift speeds thus removes the ultraviolet catastrophe, because the growth rate stays bounded, but the wave still grows at arbitrarily short wavelengths.
This short-wavelength growth is a consequence of the idealized sharp upper edge of the top-hat, beyond which no faster grains are left to cancel the slower ones.
In Section~\ref{sec:smooth}, we show that smoothing this edge restores a cutoff, which moves to shorter wavelengths as the smoothing narrows.
For a dusty outflow, this identifies the part of the grain population that a model has to resolve to predict the shortest unstable wavelength: the fastest grains, and how sharply their abundance falls off.

\section{Model}
\label{sec:model}

We consider an isothermal gas with sound speed $\cs$ and a continuum of pressureless dust fluids, labeled by their stopping time $\tau$.
Each dust fluid exchanges momentum with the gas through linear drag, with a stopping time that does not depend on the gas density or on the relative velocity.
In the frame of the unperturbed gas, a constant acceleration $\bm a$ drives all dust fluids, and drag balances it at the drift velocity $\bm v=\bm a\tau$.
Drift speed and stopping time are therefore equivalent labels for the dust.

We describe the dust by its distribution of drift speeds, such that $w(v)\diff v$ is the fraction of the dust mass that drifts at speeds between $v$ and $v+\diff v$, and $\int_0^\infty\diff v\,w(v)=1$.
We write
\begin{equation}
  \avg{Q}=\int_0^\infty\diff v\,w(v)\,Q
  \label{eq:average}
\end{equation}
for the mass-weighted average of a quantity $Q$ that depends on the drift speed.

The unperturbed state is uniform, with gas density $\rho_{\mathrm g}$ and density $\rho_{\mathrm d}$ for each dust fluid.
We denote the velocity perturbations of the gas and dust by $\delta\bm u_{\mathrm g}$ and $\delta\bm u_{\mathrm d}$, and their density perturbations by $\delta\rho_{\mathrm g}$ and $\delta\rho_{\mathrm d}$, and take all perturbations to be proportional to ${\exp(i\bm k\dotprod\bm r-i\omega t)}$.
The continuity and momentum equations for the gas are then
\begin{align}
  -i\omega\,\delta\rho_{\mathrm g}/\rho_{\mathrm g}+i\bm k\dotprod\delta\bm u_{\mathrm g}
  &=0,\label{eq:gas-continuity}\\
  -i\omega\,\delta\bm u_{\mathrm g}+i\cs^2\bm k\,\delta\rho_{\mathrm g}/\rho_{\mathrm g}
  &=\delta\bm f,\label{eq:gas-momentum}
\end{align}
where
\begin{equation}
  \delta\bm f=\mu\avg{(\delta\bm u_{\mathrm d}-\delta\bm u_{\mathrm g})/\tau}+\mu\bm a\left(\avg{\delta\rho_{\mathrm d}/\rho_{\mathrm d}}-\delta\rho_{\mathrm g}/\rho_{\mathrm g}\right)
  \label{eq:drag}
\end{equation}
is the perturbed drag force per unit gas mass and $\mu$ is the total dust-to-gas mass ratio.
The first term of $\delta\bm f$ comes from the relative velocity, and the second from the perturbed dust-to-gas density ratio acting on the equilibrium drag force $\bm a$ per unit dust mass.
The continuity and momentum equations for each dust fluid are
\begin{align}
  -i(\omega-\bm k\dotprod\bm v)\,\delta\rho_{\mathrm d}/\rho_{\mathrm d}+i\bm k\dotprod\delta\bm u_{\mathrm d}
  &=0,\label{eq:dust-continuity}\\
  -i(\omega-\bm k\dotprod\bm v)\,\delta\bm u_{\mathrm d}
  &=-(\delta\bm u_{\mathrm d}-\delta\bm u_{\mathrm g})/\tau.\label{eq:dust-momentum}
\end{align}

\section{Dispersion relation}
\label{sec:dispersion}

Projecting the momentum equations onto $\bm k$ gives a closed system for the density perturbations and the velocity components along $\bm k$, which drive the perpendicular components without being affected by them.
Eliminating the dust perturbations and the gas-velocity divergence from this system gives $D_{\bm k}(\omega)\,\delta\rho_{\mathrm g}=0$, with
\begin{equation}
  \begin{aligned}
    D_{\bm k}(\omega)={}&\omega^2-k^2\cs^2+i\mu\left(\bm k\dotprod\bm a+\omega\avg{\tau^{-1}}\right)\\
    &-i\mu\omega^2\avg*{\frac{1}{\tau}\left(\frac{1}{\omega-\bm k\dotprod\bm v}-\frac{1}{\omega-\bm k\dotprod\bm v+i/\tau}\right)}.
  \end{aligned}
  \label{eq:dispersion}
\end{equation}

The average in the last term of Equation~\eqref{eq:dispersion} contains the advection pole at $\omega=\bm k\dotprod\bm v$ and the drag-relaxation pole at $\omega=\bm k\dotprod\bm v-i/\tau$ of the dust fluid with drift speed $v$.
As $v$ ranges over the distribution, these poles trace two singular contours in the complex $\omega$-plane, part of the real axis and a curve below it.
The average jumps across these contours.
Evaluated as written, Equation~\eqref{eq:dispersion} therefore breaks down at marginal stability, where the frequency of a mode reaches the contour on the real axis, which makes growth rates close to zero difficult to compute \citep{Paardekooper2025}.
The physically correct dispersion function follows from the initial-value problem through the Landau prescription \citep{Landau1946}: $D_{\bm k}$ is defined by Equation~\eqref{eq:dispersion} in the upper half-plane and continued analytically through these contours, as in inviscid shear flows \citep{Briggs1970}.
The roots of the continued $D_{\bm k}$ then vary smoothly through marginal stability, so we can follow each mode from growth into damping.

For real perturbations, a mode at $(\bm k,\omega)$ is accompanied by one at $(-\bm k,-\omega^*)$ with the same growth rate $\gamma=\Im\omega$, so it suffices to consider $\bm k\dotprod\bm a\ge0$.
We follow the forward sound wave, whose frequency tends to $\omega=k\cs$ as $\mu\to0$.
Its frequency is a root of $D_{\bm k}(\omega)=0$, which we continue numerically from the dust-free limit, first in $\mu$ and then in the angle between $\bm k$ and $\bm a$.
At each wavenumber, we take the largest growth rate of the forward sound wave over orientation (Appendix~\ref{app:numerics}).
Our results concern this mode alone.
Other modes can grow faster, for example the backward sound wave at long wavelengths \citep{Squire2022,Paardekooper2025}.

\section{What drives the instability}
\label{sec:drive}

We use the energy budget of the wave to determine which dust fluids drive the forward sound wave and which damp it.
The energy of the wave per unit gas mass is
\begin{equation}
  E=\frac{|\delta\bm u_{\mathrm g}|^2}{2}+\frac{\cs^2|\delta\rho_{\mathrm g}/\rho_{\mathrm g}|^2}{2},
  \label{eq:energy}
\end{equation}
the sum of its kinetic and compressional parts.
It is proportional to ${|\exp(-i\omega t)|^2}={\exp(2\gamma t)}$, so the growth rate is
\begin{equation}
  \gamma=\frac{1}{2E}\frac{\diff E}{\diff t}.
  \label{eq:growth-work}
\end{equation}
Multiplying Equation~\eqref{eq:gas-momentum} by $\delta\bm u_{\mathrm g}^*$ and Equation~\eqref{eq:gas-continuity} by $\cs^2\delta\rho_{\mathrm g}^*/\rho_{\mathrm g}$, adding, and taking the real part gives
\begin{equation}
  \frac{\diff E}{\diff t}=\Re\left(\delta\bm u_{\mathrm g}^*\dotprod\delta\bm f\right),
  \label{eq:energy-equation}
\end{equation}
where the right-hand side is the rate at which the perturbed drag does work on a unit mass of gas.
Because of the real part, only the part of $\delta\bm f$ in phase with the gas velocity does work.

In this section and the next, we work to first order in $\mu$.
At this order, $E$ and the work rate can be evaluated for the forward sound wave of the dust-free gas, for which $\omega=k\cs$ and $\delta\bm u_{\mathrm g}$ is parallel to $\bm k$.
By Equation~\eqref{eq:gas-continuity}, the two parts of $E$ in Equation~\eqref{eq:energy} are then equal, so that $E=|\delta\bm u_{\mathrm g}|^2$.
A dust fluid with drift velocity $\bm v$ sees the wave at the Doppler-shifted frequency
\begin{equation}
  \omega_{\mathrm d}=\omega-\bm k\dotprod\bm v.
  \label{eq:doppler-frequency}
\end{equation}
In terms of $\omega_{\mathrm d}$, Equation~\eqref{eq:dust-momentum} gives the dust velocity
\begin{equation}
  \delta\bm u_{\mathrm d}=\frac{\delta\bm u_{\mathrm g}}{1-i\omega_{\mathrm d}\tau}.
  \label{eq:dust-velocity-response}
\end{equation}
The dust follows the gas with a delay of less than a quarter of a cycle and with an amplitude that falls off once $|\omega_{\mathrm d}|\tau$ exceeds unity.
The frequency that matters is the Doppler-shifted one, so a dust fluid close to resonance moves with the gas at any wavelength.

Inserting the dust velocity from Equation~\eqref{eq:dust-velocity-response} and the dust density from Equation~\eqref{eq:dust-continuity} into Equations~\eqref{eq:drag} and~\eqref{eq:energy-equation} gives the work rate, and Equation~\eqref{eq:growth-work} then gives
\begin{equation}
  \gamma=\frac{\mu}{2}\avg*{-\frac{\omega_{\mathrm d}^2\tau}{1+\omega_{\mathrm d}^2\tau^2}+\frac{\bm k\dotprod\bm a}{\omega_{\mathrm d}(1+\omega_{\mathrm d}^2\tau^2)}}-\frac{\mu}{2}\,\frac{\bm k\dotprod\bm a}{\omega}.
  \label{eq:growth-first-order}
\end{equation}
Because $\omega=k\cs$ is real at this order, the second term has a pole where $\omega_{\mathrm d}$ vanishes.
Since this term arises from the real part in Equation~\eqref{eq:energy-equation}, its average is a principal value.
To locate the pole, we introduce the component of the wavevector along the drift,
\begin{equation}
  \kpar=k\cos\theta,
  \label{eq:parallel-wavenumber}
\end{equation}
where $\theta$ is the angle between the wavevector and the drift.
Then $\bm k\dotprod\bm v=\kpar v$ and likewise $\bm k\dotprod\bm a=\kpar\arel$, and the Doppler-shifted frequency vanishes at the resonant speed $v=\omega/\kpar$.

The three terms of Equation~\eqref{eq:growth-first-order} come from the relative velocity, the dust density perturbation, and the gas density perturbation in Equation~\eqref{eq:drag}, and we call them the friction, dust-compression, and gas-compression terms.
The friction term arises because the dust lags the gas velocity, and the gas loses energy dragging it along.
The dust-compression term arises because the equilibrium drag on the gas is proportional to the dust density, so the gas is pushed harder where the dust is compressed.
The gas-compression term arises because the gas is compressed where it moves in the direction of propagation, which lowers the dust-to-gas ratio there and with it the drag force per unit gas mass.
It does not depend on the drift speed, so it is not averaged over the dust fluids.

Each compression term contains $\bm k\dotprod\bm a$ divided by the frequency at which the fluid sees the wave, $\omega$ for the gas and $\omega_{\mathrm d}$ for the dust.
By Equations~\eqref{eq:gas-continuity} and~\eqref{eq:dust-continuity}, the ratio of the wavenumber to this frequency converts the velocity of a fluid along $\bm k$ into its fractional compression.
The equilibrium drag acts on this compression along the drift, but the gas moves along $\bm k$, so only the component $\arel\cos\theta$ does work on the wave.
The friction term is always negative, and the gas-compression term is negative because the forward sound wave travels along the drift, $\omega/\kpar>0$, so only the compression of the dust can drive the wave.
This agrees with \citet{Paardekooper2025}, who found the dust density perturbation destabilizing and the gas density and relative velocity perturbations stabilizing.

Each dust fluid contributes to the dust-compression term with the sign of $\omega_{\mathrm d}/\kpar$, so dust fluids that drift slower than the resonant speed $\omega/\kpar=\cs/\cos\theta$ drive the wave, and faster ones damp it.
Relative to a slower dust fluid, the wave pattern moves along the drift, so by Equation~\eqref{eq:dust-continuity} the dust is compressed where it moves along the drift.
Because the dust lags the gas by less than a quarter of a cycle, the gas moves the same way there.
The harder push on the gas at the compressions also points along the drift, so it does positive work and amplifies the wave.
A wave of larger amplitude in turn compresses the dust more, so the growth is exponential.
This is the feedback that \citet{Magnan2024a} described for a single grain size at resonance.
For a faster dust fluid, the compressions sit where the gas moves against the drift, so the push does negative work and damps the wave.

\section{Averaging over drift speeds}
\label{sec:spread}

For a single grain size, all the dust is at resonance together, and the dust-compression term of Equation~\eqref{eq:growth-first-order} diverges there, so the first-order result does not hold.
In a growing wave, however, $\omega_{\mathrm d}$ cannot vanish, and the growth rate scales as $\mu^{1/2}$ or, at the shortest wavelengths, as $\mu^{1/3}$ \citep{Hopkins2018,Magnan2024a}, as we show in Appendix~\ref{app:resonance}.

For a distribution of drift speeds with the resonant speed $\omega/\kpar$ in its interior, by contrast, the dust-compression term is finite.
To see how the average removes the divergence, we split the dust-compression term using
\begin{equation}
  \frac{1}{\omega_{\mathrm d}(1+\omega_{\mathrm d}^2\tau^2)}=\frac{1}{\omega_{\mathrm d}}-\frac{\omega_{\mathrm d}\tau^2}{1+\omega_{\mathrm d}^2\tau^2}.
  \label{eq:dust-compression-split}
\end{equation}
Only the first term on the right has a pole.
Its contribution to Equation~\eqref{eq:growth-first-order} is proportional to $\avg{\kpar/\omega_{\mathrm d}}$, which does not depend on wavenumber because $\omega$ is proportional to $k$.
For the top-hat distribution
\begin{equation}
  w(v)=
  \begin{cases}
    (\vmax-\vmin)^{-1}, & \vmin\le v\le\vmax,\\
    0, & \text{otherwise},
  \end{cases}
  \label{eq:top-hat}
\end{equation}
it is
\begin{equation}
  \avg*{\frac{\kpar}{\omega_{\mathrm d}}}=\frac{1}{\vmax-\vmin}\ln\left|\frac{\omega-\kpar\vmin}{\omega-\kpar\vmax}\right|.
  \label{eq:top-hat-log}
\end{equation}
The average is finite because dust fluids at equal distances on either side of resonance contribute with opposite signs and cancel in pairs, so the result depends only on how far the resonance lies from $\vmin$ and $\vmax$.
The second term on the right of Equation~\eqref{eq:dust-compression-split} has no pole and describes the lag of the dust behind the gas.
At long wavelengths its contribution is small, and the logarithm, which is positive when the resonant speed lies closer to $\vmax$ than to $\vmin$, can drive the wave.

\begin{figure*}
  \centering
  \input{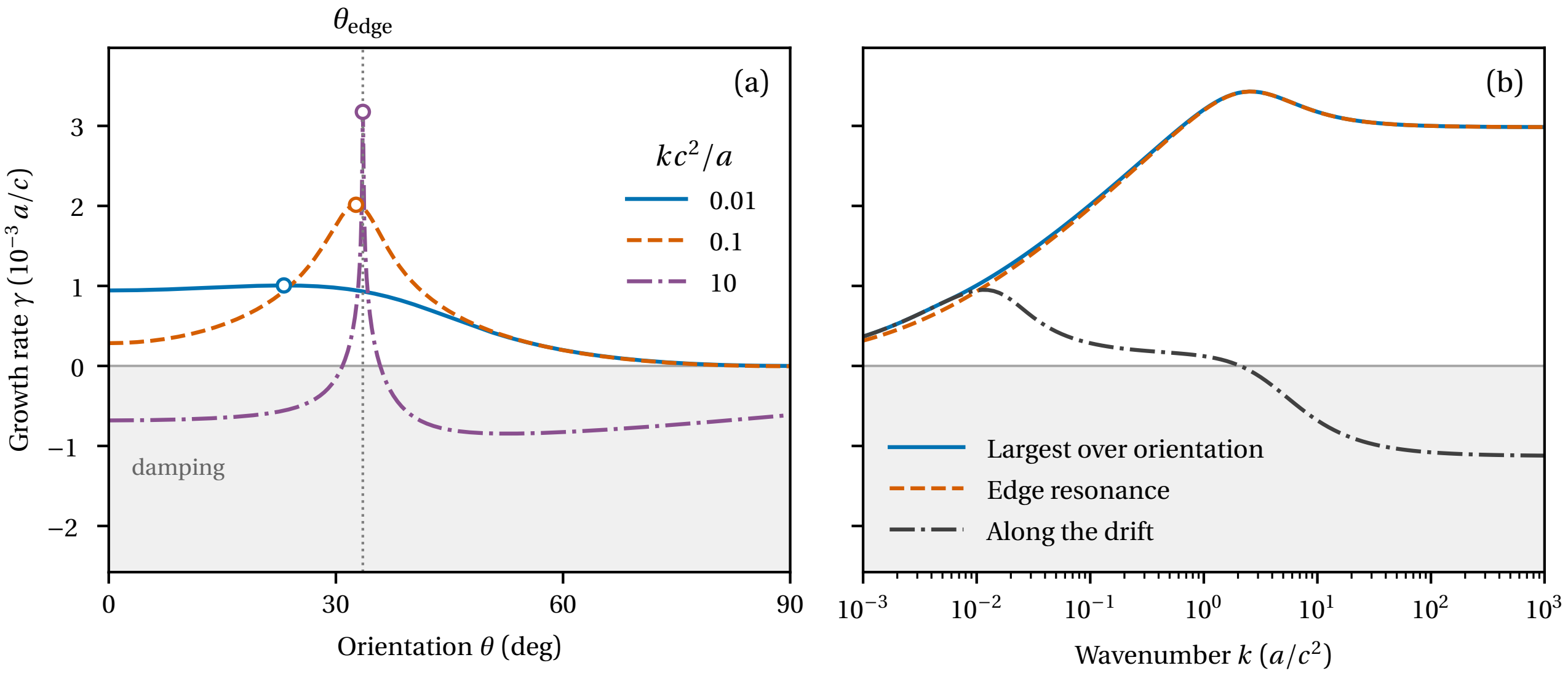}%
  \caption{
    Growth of the forward sound wave for the top-hat distribution of Equation~\eqref{eq:top-hat} with $\vmin=\cs/2$, $\vmax=6\cs/5$, and $\mu=10^{-3}$.
    (a) Growth rate as a function of orientation at three wavenumbers.
    Circles mark the maxima, and the dotted line marks the edge angle.
    (b) Largest growth rate over orientation, growth at the edge resonance, and growth along the drift, as functions of wavenumber.
    The shaded region denotes damping.
  }
  \label{fig:orientation}
\end{figure*}

At short wavelengths, the dust-compression term can no longer drive a wave whose resonance lies inside the distribution, because only dust fluids close to resonance contribute to it and these cancel in pairs.
A dust fluid with $|\omega_{\mathrm d}|\tau\gg1$ sees the wave oscillate many times per stopping time and cannot follow it.
For such a fluid, the two terms on the right of Equation~\eqref{eq:dust-compression-split} cancel.
Near resonance, $\tau\approx\omega/(\kpar\arel)$ because $\tau=v/\arel$, so that $|\omega_{\mathrm d}|\tau\approx(\omega/\arel)|v-\omega/\kpar|$, where $\omega=k\cs$.
The dust fluids with $|\omega_{\mathrm d}|\tau\lesssim1$, which do contribute, therefore have drift speeds in the range
\begin{equation}
  |v-\omega/\kpar|\lesssim\frac{\arel}{k\cs},
  \label{eq:window}
\end{equation}
which we call the resonant window.
As the wavenumber increases, the window narrows, the pairwise cancellation becomes ever more complete, and the friction and gas-compression terms prevail.

Because the dust-compression term depends on where the resonance lies in the distribution, a small dust-to-gas ratio alone does not make Equation~\eqref{eq:growth-first-order} accurate.
The dust changes the frequency of the wave, by an amount of order $\mu\arel/\cs$, which displaces the resonant speed from $\cs/\cos\theta$ by about $\mu\arel/(\kpar\cs)$.
Equation~\eqref{eq:growth-first-order} neglects this displacement, so it holds only where the dust-compression term changes little when the resonant speed moves by this amount (Appendix~\ref{app:resonance}).
For the top-hat, Equation~\eqref{eq:top-hat-log} shows that the displacement must then be small compared with the distance from the resonant speed to the nearer edge.
This fails at long wavelengths, and at every wavelength for a resonance at a sharp edge, where Equation~\eqref{eq:growth-first-order} diverges as it does for a single grain size.
We therefore use Equation~\eqref{eq:growth-first-order} only to identify which dust fluids drive the wave, and take all growth rates from Equation~\eqref{eq:dispersion}.

\section{Orientation dependence}
\label{sec:sharp}

For $k\gg\mu\arel/\cs^2$, the forward sound wave has $\omega\approx k\cs$, so the resonant speed $\omega/\kpar$ is $\cs/\cos\theta$.
A wave along the drift therefore resonates with grains that drift at the sound speed, and tilting the wavevector brings faster grains into resonance.

Because $\bm v=\bm a\tau$, the orientation enters Equation~\eqref{eq:dispersion} only through $\bm k\dotprod\bm a=\kpar\arel$, so an oblique wave behaves like a wave along the drift with the acceleration reduced to $\arel\cos\theta$, which slows every dust fluid by the same factor $\cos\theta$.
For a single grain size, a one-dimensional model along the drift therefore loses no generality, because the resonant oblique wave at any supersonic drift speed is equivalent to the wave along the drift at sonic drift speed \citep{Magnan2024a}.
For a spread of drift speeds, however, slowing every dust fluid by $\cos\theta$ shifts the whole distribution relative to the sound speed and so changes which grains are resonant.
Each orientation then corresponds to a one-dimensional problem with a different distribution of drift speeds.
The calculation of \citet{Paardekooper2025}, for a single distribution, therefore describes a single orientation, the one along the drift.

For the top-hat of Equation~\eqref{eq:top-hat} with $\vmin<\cs<\vmax$, the dust contains both subsonic and supersonic grains.
Along the drift, the resonant grains drift at the sound speed and lie inside the distribution.
The fastest grains come into resonance when the wavevector is tilted to the edge angle $\theta_{\mathrm{edge}}$, given by
\begin{equation}
  \cos\theta_{\mathrm{edge}}=\frac{\cs}{\vmax}.
  \label{eq:edge-angle}
\end{equation}
We call the resonance at this angle the edge resonance.
At larger angles no grains are resonant.
For our numerical examples we adopt the parameters of \citet[their Figure~5]{Paardekooper2025}, $\vmin=\cs/2$ and $\vmax=6\cs/5$, together with the largest of their dust-to-gas ratios, $\mu=10^{-3}$.

Figure~\ref{fig:orientation}(a) shows the growth rate as a function of orientation at three wavenumbers.
At long wavelengths the growth depends only weakly on orientation, and the fastest growth occurs at an intermediate angle.
As the wavenumber increases, growth along the drift turns into damping, while a peak develops at the edge angle and narrows.
At short wavelengths only waves close to resonance with the fastest grains grow.

Figure~\ref{fig:orientation}(b) compares the growth rate along the drift and at the edge resonance with the largest growth rate over orientation, as functions of wavenumber.
Along the drift, growth peaks at long wavelengths and ceases at a cutoff wavenumber, in agreement with \citet{Paardekooper2025}.
The peak, near $k\approx10\,\mu\arel/\cs^2$, lies where the dust has raised the phase speed of the wave, by an amount of order $\mu\arel/(k\cs)$, far enough for the resonance to come close to the fastest grains.
Equation~\eqref{eq:growth-first-order} does not capture this peak.
The cutoff lies at $k\approx2\,\arel/\cs^2$, and beyond it the wave is damped.
The largest growth rate over orientation, by contrast, is positive at every wavenumber we computed, up to $k=10^4\,\arel/\cs^2$.
Except at the longest wavelengths, it is attained close to the edge resonance, rises to a maximum, and then levels off at a finite value.

Along the drift and at intermediate angles, the resonance lies inside the distribution, and growth ceases once the resonant window of Equation~\eqref{eq:window} is narrow enough for slower and faster dust fluids to cancel.
\citet[their Appendix~A3]{Squire2022} invoked the same cancellation to explain why, for a distribution of grain sizes, growth survives only near resonance with the fastest grains.
At the edge angle, the resonance sits at the sharp upper edge, $\omega=\kpar\vmax$.
There the logarithm in Equation~\eqref{eq:top-hat-log} diverges, because the faster dust fluids that would cancel the slower ones are missing, while the contribution from the second term of Equation~\eqref{eq:dust-compression-split} stays finite.
As for a single grain size, the divergence is limited because $\omega_{\mathrm d}$ cannot vanish in a growing wave.
The growth rate then levels off at short wavelengths, at a value of order $(\mu\arel/\cs)\ln(1/\mu)$ (Appendix~\ref{app:resonance}).
Growth at short wavelengths therefore relies on the sharp edge, which we smooth in Section~\ref{sec:smooth}.

\section{Smoothing and the cutoff}
\label{sec:smooth}

\begin{figure}
  \centering
  \input{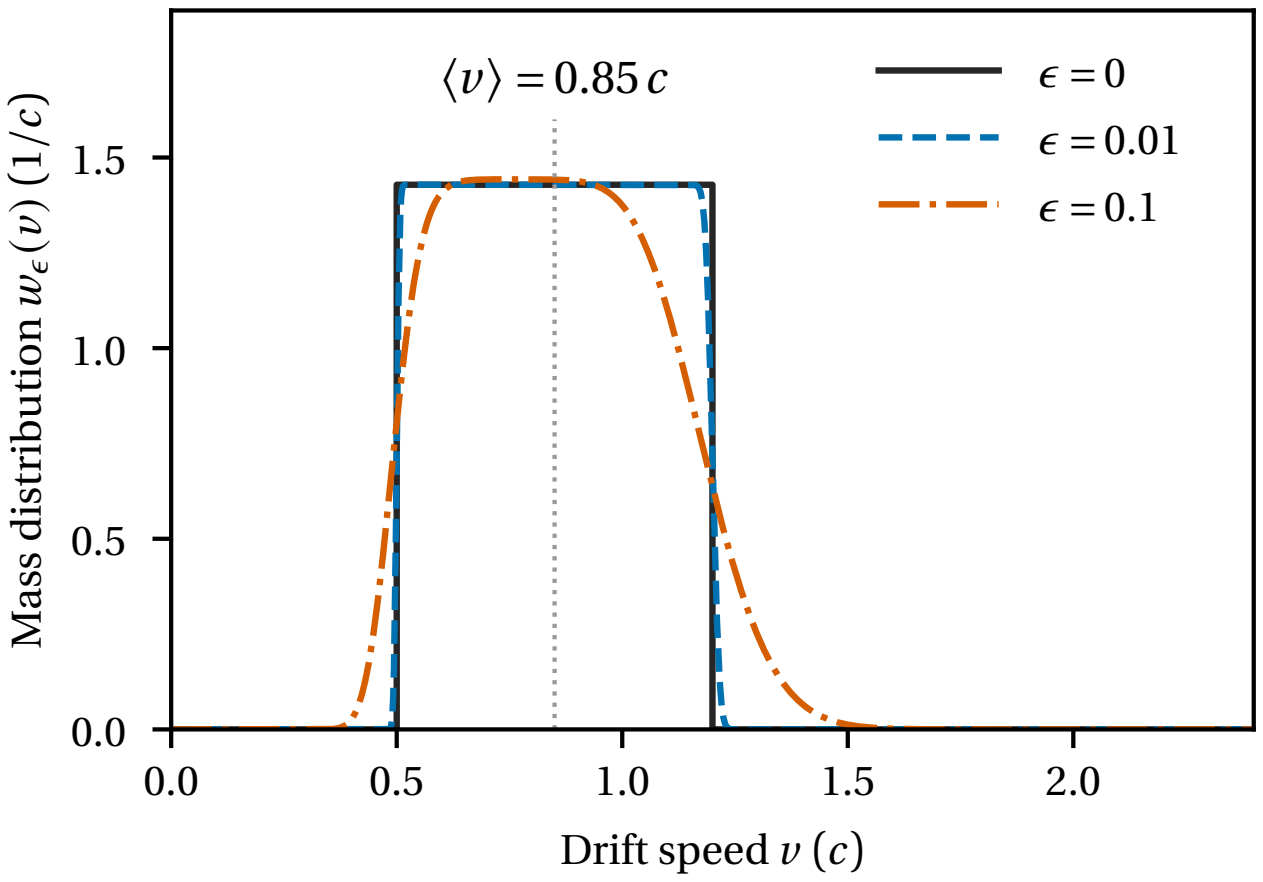}%
  \caption{
    The top-hat distribution of drift speeds with $\vmin=\cs/2$ and $\vmax=6\cs/5$ ($\epsilon=0$) and its smoothed versions, Equation~\eqref{eq:smoothed}, for two widths~$\epsilon$.
    All three distributions have the same mean drift speed $\avg{v}=0.85\cs$, marked by the dotted line.
  }
  \label{fig:smoothing}
\end{figure}

The sharp upper edge of the top-hat is an idealization.
Models of interstellar dust commonly let the size distribution fall off smoothly at large sizes rather than end at a largest grain \citep[e.g.,][see \citealt{Calura2026} for a review]{Weingartner2001}.
Because the drift speed increases with grain size, the distribution of drift speeds then falls off smoothly as well.
We denote the top-hat defined in Equation~\eqref{eq:top-hat} by $w_0(v)$ and round its edges by spreading the dust at each drift speed $v'$ over a range of speeds,
\begin{equation}
  w_\epsilon(v)=\int_0^\infty\diff v'\,K_\epsilon(v,v')\,w_0(v'),
  \label{eq:smoothed}
\end{equation}
with the kernel
\begin{equation}
  K_\epsilon(v,v')=\frac{1}{\sqrt{2\pi}\,\epsilon v}
  \exp\left[-\frac{1}{2\epsilon^2}\left(\ln\frac{v}{v'}+\frac{\epsilon^2}{2}\right)^2\right].
  \label{eq:kernel}
\end{equation}
This is a Gaussian of width $\epsilon$ in $\ln v$, shifted so that its mean speed is $v'$.
Smoothing in $\ln v$ keeps all speeds positive.
It spreads each drift speed by the same fraction $\epsilon$, so the upper edge of the top-hat is rounded over a range of speeds of about $\epsilon\vmax$.
For every $\epsilon>0$, the smoothed distribution extends over all positive drift speeds, and we keep both tails, since cutting them off would create new edges.
The top-hat is recovered as $\epsilon\to0$, and Figure~\ref{fig:smoothing} shows the smoothed distributions for $\epsilon=0.01$ and $0.1$.
Equations~\eqref{eq:average} and~\eqref{eq:dispersion} then hold with $w(v)=w_\epsilon(v)$.
We keep $\vmin$, $\vmax$, and $\mu$ fixed and vary $\epsilon$.

\begin{figure}
  \centering
  \input{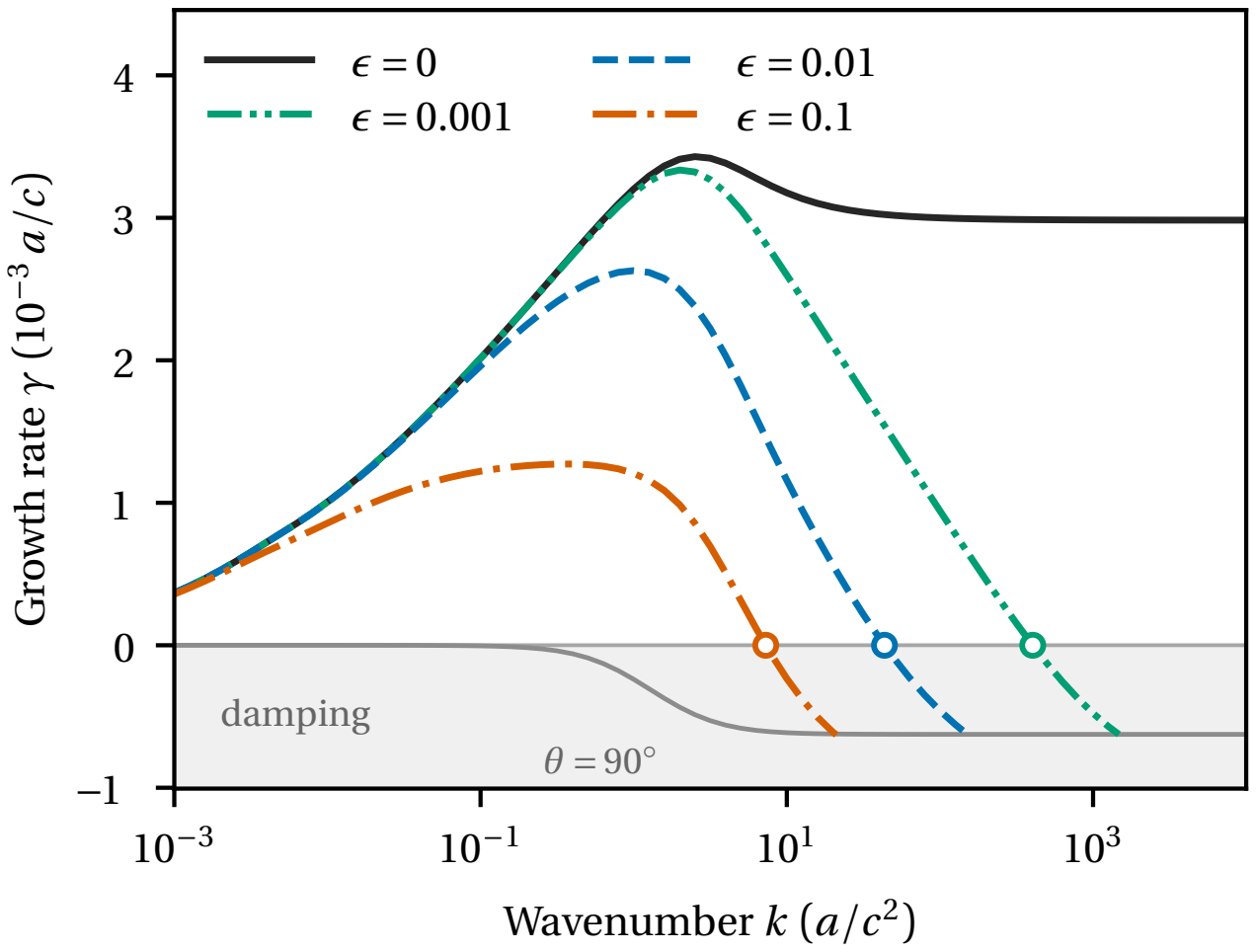}%
  \caption{
    Growth rate of the forward sound wave at the peak of its angular profile for the top-hat ($\epsilon=0$) and for the smoothed distributions of Equation~\eqref{eq:smoothed} with three widths~$\epsilon$, for $\mu=10^{-3}$.
    Each branch is followed continuously into the damped regime until propagation perpendicular to the drift ($\theta=90^\circ$, gray curve) becomes less damped.
    Where it is positive, the growth rate at the peak is the largest growth rate over orientation.
    Open circles mark the cutoff wavenumbers, and the shaded region denotes damping.
  }
  \label{fig:smoothed-orientation}
\end{figure}

Figure~\ref{fig:smoothed-orientation} shows the largest growth rate over orientation for the top-hat and for three smoothing widths, $\epsilon=0.001$, $0.01$, and $0.1$.
At the longest wavelengths, smoothing has little effect.
At shorter wavelengths, it lowers the growth rate and moves its peak to longer wavelengths, the more so the wider the smoothing, while the fastest growth still occurs close to the edge angle, within about $3^\circ$ even for $\epsilon=0.1$.
Unlike for the top-hat, growth then ceases at a cutoff wavenumber, which is larger the narrower the smoothing.
Beyond the cutoff, the forward sound wave is damped at every orientation, up to the largest wavenumber we computed, $k=10^4\,\arel/\cs^2$.

The resonant window picture of Section~\ref{sec:spread} explains why smoothing restores a cutoff.
Within this window, the contributions of slower and faster dust fluids nearly cancel, and the part that survives decreases as the window narrows, unless the distribution changes abruptly within it.
At the edge resonance of the top-hat, the window always contains the full drop of the distribution at its sharp edge, so the drive does not decrease with wavenumber, which is why the growth levels off instead of ceasing.
A smooth edge, by contrast, spreads this drop over a range of speeds of about $\epsilon\vmax$.
Once the window has narrowed to about this range, it no longer contains the full drop, and the drive weakens as the window narrows further, until the friction and gas-compression terms prevail at the cutoff.
The window captures the largest part of the drop where the distribution falls most steeply, so the fastest growth resonates with the grains there.
Because the window of Equation~\eqref{eq:window} is about $\arel/(k\cs)$ wide, the cutoff wavenumber is
\begin{equation}
  k_{\mathrm{cut}}\sim\frac{\arel}{\epsilon\cs\vmax},
  \label{eq:cutoff-estimate}
\end{equation}
so it increases in proportion to $1/\epsilon$ as the smoothing narrows.

\begin{figure}
  \centering
  \input{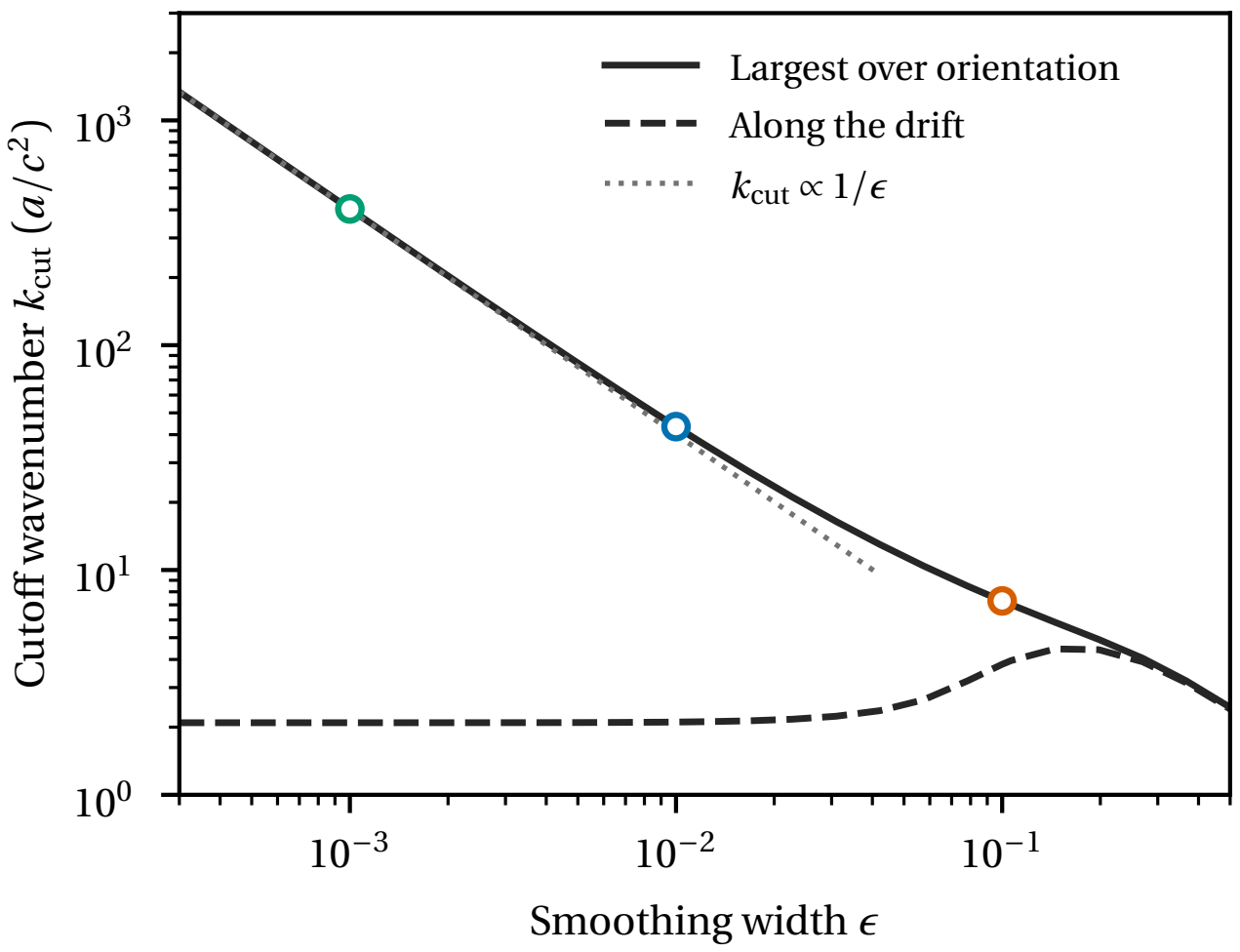}%
  \caption{
    Cutoff wavenumber as a function of the smoothing width $\epsilon$, for the largest growth rate over orientation (solid) and for waves along the drift (dashed), with $\vmin=\cs/2$, $\vmax=6\cs/5$, and $\mu=10^{-3}$.
    The dotted line is proportional to $1/\epsilon$, and open circles mark the widths of Figure~\ref{fig:smoothed-orientation}.
  }
  \label{fig:cutoff-width}
\end{figure}

Figure~\ref{fig:cutoff-width} confirms the scaling of Equation~\eqref{eq:cutoff-estimate}.
For narrow smoothing, the cutoff of the largest growth rate over orientation follows the $1/\epsilon$ law, with a coefficient of about one half for our parameters, and for wider smoothing it decreases more slowly.
Growth at arbitrarily short wavelengths is therefore special to the sharp edge: any smoothing, however narrow, restores a cutoff, only at a shorter wavelength.
Along the drift, the resonance lies inside the distribution, where narrow smoothing changes little.
The cutoff then stays close to its top-hat value, and only wide smoothing moves it.
The cutoffs of the largest growth rate do not depend on the dust-to-gas ratio over the range we tested, $10^{-5}\le\mu\le10^{-3}$, for the reason given in Appendix~\ref{app:resonance}.

\section{Discussion}
\label{sec:discussion}

How the acoustic RDI behaves at short wavelengths depends on how the dust is distributed in drift speed.
For a single grain size, all the dust is resonant, and the growth rate increases without limit with wavenumber.
With a distribution of drift speeds, only grains close to resonance are compressed appreciably in a short wave, and of these the slower ones drive it and the faster ones damp it.
At a sharp upper edge of the distribution, the faster grains are missing, so the wave resonant with the grains at the edge grows at every wavelength, at a rate that levels off.
Where the distribution is smooth, slower and faster grains nearly cancel, and growth ceases beyond a cutoff wavenumber.
The growth rate is proportional to $\mu$ only in this last case.
At a sharp edge it is of order $(\mu\arel/\cs)\ln(1/\mu)$, and for a single grain size it scales as $\mu^{1/2}$ or, at the shortest wavelengths, as $\mu^{1/3}$, because in these two cases the growth of the wave itself limits the dust-compression term (Appendix~\ref{app:resonance}).
Of the three cases, only the single grain size has an ultraviolet catastrophe.
Even a narrow distribution grows like a single grain size only as long as the wave does not resolve its spread of drift speeds \citep{Paardekooper2025}.
Once it does, this growth ends for the same reason that growth ceases for a smooth distribution: the slower and faster grains on either side of the resonance cancel.

The stabilization of short wavelengths found by \citet{Paardekooper2025} holds for waves along the drift, the direction of their one-dimensional calculation.
A calculation along the drift, however, misses both the fastest growth and the shortest unstable wavelength, which belong to oblique waves close to resonance with the fastest grains.
For the top-hat, the fastest growth is several times faster than along the drift and occurs at much shorter wavelengths (Figure~\ref{fig:orientation}(b)).
The same distribution thus shows both the cutoff that \citet{Paardekooper2025} found along the drift and the growth close to resonance with the fastest grains that \citet{Squire2022} found for oblique waves.
With a smooth edge, a calculation along the drift places the cutoff at a longer wavelength than the cutoff of the largest growth rate, by a factor that grows without bound as the edge sharpens (Figure~\ref{fig:cutoff-width}).
The two cutoffs approach each other only for wide smoothing.

The shortest unstable wavelength is therefore set by how sharply the distribution of drift speeds ends at its fastest grains, rather than by the spread of drift speeds.
For $\epsilon=0.1$, the cutoff wavelength is of order the stopping length $\cs^2/\arel$ of a grain that drifts at the sound speed, and it shrinks in proportion to $\epsilon$ as the edge sharpens.
Size distributions truncated at a largest grain, such as the power law of \citet{Mathis1977}, have a sharp upper edge in drift speed when the drift speed increases with grain size, like the top-hat.
Distributions that fall off smoothly at large sizes, such as those of \citet{Weingartner2001}, instead lead to a cutoff.
What matters in either case is the distribution of drift speeds rather than of grain sizes.
Even a broad range of grain sizes can have nearly a single drift speed \citep{Squire2022}, in which case all the grains are resonant together, as for a single grain size.

In a radiation-driven stellar wind, the drift can itself set how sharply the distribution ends.
In models of carbon-star winds with low mass-loss rates, \citet{Kruger1997} found that grains larger than about 1\,\textmu m drift fast enough to be eroded by collisions with the gas, which cuts off the size distribution steeply at large sizes.
Our results suggest that the quantity to examine in such a model is how rapidly the dust mass falls off with drift speed at its upper end.
A stability analysis restricted to radial perturbations of such a wind corresponds to waves along the drift, and would miss the oblique waves that grow at shorter wavelengths.
Grains that drift this fast have stopping times that depend on their velocity relative to the gas, however, which our model does not include.

In a simulation of a dust population with a sharp edge, the forward sound wave grows at every wavelength, so its shortest growing wavelength would be set by the resolution or by numerical diffusion.
Gas viscosity and dust diffusion, which we have neglected, damp perturbations at rates that increase with wavenumber and would likewise end the growth at a finite wavenumber.
With a rounded edge, we expect the shortest unstable wavelength to be set by whichever of this diffusive cutoff and the edge cutoff lies at the longer wavelength.
Whatever sets it, the shortest unstable wavelength bounds the smallest structures that the forward sound wave can seed in the dust, and how the dust then concentrates lies beyond linear theory.

\citet{Squire2022} found that the growth rate of the forward sound wave resonant with the fastest grains increases with wavenumber, whereas for the top-hat the largest growth rate levels off.
The two results need not conflict.
Their calculation reaches only $k\cs\taumax\lesssim1$, where $\taumax$ is the stopping time of their largest grains, and over this range our largest growth rate also increases with wavenumber, more slowly than for a single grain size, as theirs does.
It levels off only at shorter wavelengths, after passing through its maximum (Figure~\ref{fig:orientation}(b)).
Their calculation also differs from ours in the drag law, in which the stopping time depends on the gas density and on the relative velocity, and in the distribution, a truncated power law in grain size with most of the mass in the largest grains \citep{Mathis1977}.
This distribution has a sharp upper edge in drift speed, but we have not shown that the growth rate levels off for their drag law.

For the streaming instability \citep{Youdin2005}, the RDI of inertial waves in a rotating disk \citep{Squire2018a}, a distribution of grain sizes slows the growth or removes it in much of parameter space \citep{Krapp2019,Paardekooper2020}.
At small dust-to-gas ratios and for a top-hat distribution of stopping times, \citet{Paardekooper2025b} found that a resonance inside the distribution damps the wave, and that growth remains only at wavevectors for which the resonance lies outside the distribution.
The settling instability of dust sinking toward the midplane of a disk, in contrast, survives a distribution of grain sizes, with growth rates that can be comparable to those for a single size \citep{Krapp2020,Paardekooper2025b}.
For the acoustic RDI, a short wave grows only if the grains slower than the resonant speed outweigh the faster ones.
A top-hat is the extreme case, because at its upper edge there are no faster grains at all.
Whether growth in other RDIs relies on the sharp edges of the assumed distribution in the same way remains to be seen.

\begin{acknowledgments}
  This work was supported by the Villum Foundation under grant number 00035884.
  We thank the Institute for Advanced Study for its hospitality during several visits in which part of this work was done.

  We used the AI assistants Claude Fable 5.2 and Claude Opus 5.5 (Anthropic), through Claude Code, to help write and revise the text under our direction, to write and test the code for the calculations, and to format the manuscript and its figures.
  We reviewed and verified all of the text, the code, and the results, and take full responsibility for the content of this work.
\end{acknowledgments}

\appendix

\section{Numerical solution of the dispersion relation}
\label{app:numerics}

We solve $D_{\bm k}(\omega)=0$ by Newton's method.
At each wavenumber, we start from the sound wave of the dust-free gas, $\omega=k\cs$, with the wavevector along the drift.
We first raise the dust-to-gas ratio from zero to its final value in small steps, and then tilt the wavevector in small steps from $\theta=0$ to $90^\circ$.
Each step starts from the root of the previous one, and is halved if the root moves too far, so that the iteration stays on the forward sound wave.

The averages in Equation~\eqref{eq:dispersion} must be continued analytically when a root crosses the real axis (Section~\ref{sec:dispersion}).
For the top-hat, the averages can be evaluated in closed form.
The second singular contour then lies a distance of order $\arel/\cs$ below the real axis and is never reached, because the roots stay within about $\mu\arel/\cs$ of the real axis.
The crossing of the real axis therefore affects only the logarithm $\ln[(\omega-\kpar\vmin)/(\omega-\kpar\vmax)]$, which jumps by $2\pi i$ if its principal value is used.
We instead let its imaginary part vary continuously from one step to the next, starting from its value for a frequency just above the real axis.
For the smoothed distributions, we evaluate the averages by Gauss--Legendre quadrature in $\ln v$.
Because $w_\epsilon(v)$ is an analytic function of $v$, we can integrate along the ray $v=r\exp(-i\epsilon)$, with $0<r<\infty$ and $\epsilon$ the smoothing width of Equation~\eqref{eq:kernel}, instead of the real axis.
The poles of the integrand that lie above the real axis for a growing wave, among them the advection pole at $v=\omega/\kpar$, then remain above the path of integration for all the damped roots we computed.

We compute the growth rate on a grid of angles that resolves the peak at the edge resonance, and refine every local maximum of the sampled values by a one-dimensional search.
The cutoff wavenumbers are the roots of the growth rate as a function of $\ln k$.
We tested the results by doubling the order of the quadrature, halving the angle of the ray, halving the spacing of the angular grid, following the root back from $90^\circ$ to $\theta=0$, and, for growing waves, evaluating Equation~\eqref{eq:dispersion} as written by adaptive quadrature along the real axis.
In every test the growth rate changes by less than $10^{-11}\,\arel/\cs$, eight orders of magnitude below the growth rates of interest, and the first three of these tests change the cutoff wavenumbers by less than one part in $10^{12}$.

\section{Growth rates at resonance}
\label{app:resonance}

The first-order growth rate, Equation~\eqref{eq:growth-first-order}, evaluates the response of the dust at the frequency of the dust-free sound wave, $\omega=k\cs$.
Here we keep the frequency of the mode itself in that response.
This shows why the growth rate scales differently with the dust-to-gas ratio for a smooth distribution, for a sharp edge, and for a single grain size.

For $k\gg\mu\arel/\cs^2$ the frequency stays close to $k\cs$.
We write $\omega=k\cs+\delta\omega$, so that $\omega_{\mathrm d}=k\cs-\kpar v+\delta\omega$ and $\omega^2-k^2\cs^2\approx2k\cs\,\delta\omega$ in Equation~\eqref{eq:dispersion}.
Setting $\omega=k\cs$ in the terms proportional to $\mu$, except in $\omega_{\mathrm d}$, and using $v=\arel\tau$, we obtain
\begin{equation}
  \delta\omega=\frac{i\mu}{2}\avg*{\frac{i\omega_{\mathrm d}+\kpar\arel/\omega_{\mathrm d}}{1-i\omega_{\mathrm d}\tau}}-\frac{i\mu}{2}\,\frac{\kpar\arel}{k\cs}.
  \label{eq:frequency-change}
\end{equation}
The growth rate is $\gamma=\Im\delta\omega$, and it reduces to Equation~\eqref{eq:growth-first-order} if $\delta\omega$ is neglected on the right-hand side.

Neglecting $\delta\omega$ changes the response of a dust fluid appreciably only if $|k\cs-\kpar v|\lesssim|\delta\omega|$, that is, if its drift speed lies within about $|\delta\omega|/\kpar$ of $\cs/\cos\theta$.
We call this range of drift speeds the band.
The three cases differ in how much of the dust the band contains.

For a smooth distribution, the band contains only a fraction of the dust, about $w\,|\delta\omega|/\kpar$, with $w$ evaluated at the resonant speed.
Each dust fluid in the band responds in proportion to $1/|\delta\omega|$, so the contribution of the band to Equation~\eqref{eq:frequency-change} does not depend on $\delta\omega$.
Neglecting $\delta\omega$ is then justified wherever the distribution changes little across the band, and the growth rate is given by Equation~\eqref{eq:growth-first-order} and is proportional to $\mu$.
For the smoothed top-hat of Section~\ref{sec:smooth} at the edge angle, the distribution falls off over a range of about $\epsilon\vmax$, and $|\delta\omega|$ is of order $\mu\arel/\cs$, so the condition is $k\gg\mu\arel/(\epsilon\cs^2)$.
The cutoff wavenumber of Equation~\eqref{eq:cutoff-estimate} exceeds this bound by a factor of order $1/\mu$ for every $\epsilon$, which is why the cutoffs do not depend on the dust-to-gas ratio.
Far beyond the cutoff, the dust-compression term vanishes, and the growth rate tends to
\begin{equation}
  \gamma=-\frac{\mu}{2}\left(\avg{\tau^{-1}}+\frac{\arel\cos\theta}{\cs}\right),
  \label{eq:smooth-limit}
\end{equation}
the sum of the friction and gas-compression terms.

For the top-hat at the edge angle, $k\cs=\kpar\vmax$, so that $\omega_{\mathrm d}=\kpar(\vmax-v)+\delta\omega$.
The band then lies at the upper edge, where the distribution changes abruptly, so $\delta\omega$ can no longer be neglected.
To the accuracy of Equation~\eqref{eq:frequency-change}, the quantity inside its average can be written as
\begin{equation}
  \frac{i\omega_{\mathrm d}+\kpar\arel/\omega_{\mathrm d}}{1-i\omega_{\mathrm d}\tau}=\frac{k\cs}{\tau}\left(\frac{1}{\omega_{\mathrm d}}-\frac{1}{\omega_{\mathrm d}+i/\tau}\right)-\frac{1}{\tau}.
  \label{eq:response-split}
\end{equation}
At short wavelengths, $\arel/(k\cs)\ll\vmax-\vmin$, the term in parentheses is appreciable only for dust fluids within the resonant window of the edge, where $\tau\approx\taumax=\vmax/\arel$.
The integral over drift speed is then elementary, and for $\gamma\taumax\ll1$ Equation~\eqref{eq:frequency-change} has the purely imaginary solution $\delta\omega=i\gamma$, with
\begin{equation}
  \gamma=-\frac{\mu}{2}\left(\avg{\tau^{-1}}+\frac{\arel\cos\theta_{\mathrm{edge}}}{\cs}\right)+\frac{\mu\arel}{2(\vmax-\vmin)}\ln\frac{1}{\gamma\taumax}.
  \label{eq:edge-balance}
\end{equation}
The first term is the right-hand side of Equation~\eqref{eq:smooth-limit} at the edge angle, and the second is the contribution of the sharp edge.
The argument of the logarithm is the ratio of the width of the resonant window, $\arel/(k\cs)$, to that of the band, $\gamma/\kpar$.
Both widths shrink in proportion to $1/k$, so Equation~\eqref{eq:edge-balance} does not contain the wavenumber, and the growth rate levels off.
Because $\gamma\taumax\ll1$ for $\mu\ll1$, the logarithm is large, and the growth rate exceeds the first-order scaling, $\gamma\propto\mu$, by a factor of order $\ln(1/\mu)$.

For a single grain size with drift speed $v$, the wave is resonant when $\kpar v=k\cs$, and then $\omega_{\mathrm d}=\delta\omega$.
All the dust lies within the band, so $\delta\omega$ cannot be neglected.
The term proportional to $1/\omega_{\mathrm d}$ then dominates the right-hand side of Equation~\eqref{eq:frequency-change}, which becomes
\begin{equation}
  \delta\omega^2\,(1-i\,\delta\omega\,\tau)=\frac{i\mu\kpar\arel}{2}.
  \label{eq:single-size-cubic}
\end{equation}
If $|\delta\omega|\tau\ll1$, the growing root is $\delta\omega=e^{i\pi/4}(\mu\kpar\arel/2)^{1/2}$, with the growth rate
\begin{equation}
  \gamma=\frac{1}{2}\,(\mu\kpar\arel)^{1/2}.
  \label{eq:single-size-sqrt}
\end{equation}
If $|\delta\omega|\tau\gg1$, the dust no longer follows the gas, the growing root is $\delta\omega=e^{i\pi/3}(\mu\kpar\arel/2\tau)^{1/3}$, and
\begin{equation}
  \gamma=\frac{\sqrt3}{2}\left(\frac{\mu\kpar\arel}{2\tau}\right)^{1/3}.
  \label{eq:single-size-cbrt}
\end{equation}
Because $\kpar\arel=k\cs/\tau$ at resonance, the first regime applies for $\mu k\cs\tau\ll1$ and the second for $\mu k\cs\tau\gg1$.
These growth rates agree with Equations~(15) and~(16) of \citet{Hopkins2018} for stopping times that do not depend on the gas density or the relative velocity, and with Equations~(10) and~(B11) of \citet{Magnan2024a}.
In both regimes the growth rate increases without limit with wavenumber.

\bibliography{references}
 \end{document}